\documentclass[letterpaper]{article} 
\usepackage{aaai2027}  
\usepackage[hyphens]{url}  
\usepackage{graphicx} 
\usepackage{natbib}  
\usepackage{caption} 
\usepackage{algorithm}
\usepackage{multirow}
\usepackage{adjustbox}
\usepackage{subcaption}
\usepackage[table]{xcolor}

\usepackage{algpseudocode}

\usepackage{newfloat}
\usepackage{listings}
\DeclareCaptionStyle{ruled}{labelfont=normalfont,labelsep=colon,strut=off} 
\floatstyle{ruled}
\newfloat{listing}{tb}{lst}{}
\floatname{listing}{Listing}

\usepackage{booktabs}

\usepackage{amsmath,amssymb}

\newif\ifwithsupp

\withsupptrue    

\title{One Voice, Unlimited Singing: Zero-Shot Speech-Based Singing Voice Cloning}

\author{
    Chaolei Han\textsuperscript{\rm 1},
    Hongsong Wang\textsuperscript{\rm 2,\rm 3}\corresponding,
    Lei Zhang\textsuperscript{\rm 4},
    Jie Gui\textsuperscript{\rm 1,\rm 5,\rm 6}\corresponding
}

\affiliations{
    \textsuperscript{\rm 1}School of Cyber Science and Engineering, Southeast University\\
    \textsuperscript{\rm 2}School of Computer Science and Engineering, Southeast University\\
    \textsuperscript{\rm 3}Key Laboratory of New Generation Artificial Intelligence Technology and Its Interdisciplinary Applications (Southeast University), Ministry of Education\\
    \textsuperscript{\rm 4}School of Electrical and Automation Engineering, Nanjing Normal University\\
    \textsuperscript{\rm 5}Purple Mountain Laboratories\\
    \textsuperscript{\rm 6}Engineering Research Center of Blockchain Application, Supervision and Management (Southeast University), Ministry of Education\\
    \{chaoleihan, hongsongwang, guijie\}@seu.edu.cn, leizhang@njnu.edu.cn
}

\begin{document}

\maketitle

\begin{abstract}
Zero-shot singing voice cloning aims to synthesize singing in the voice of an unseen speaker from a short reference recording. Existing approaches often require either singing recordings from the target speaker or explicit melody conditions, such as symbolic musical scores, note-level pitch and duration, or frame-level $F_0$ contours. Methods that use speech references typically rely on dedicated models trained with both speech and singing data. These requirements limit practical accessibility, particularly for non-expert users.
In this work, we propose R$^2$Sing, a training-free framework that enables a pretrained music generation model to generate singing in the voice of an unseen speaker from a short speech reference.
At inference time, R$^2$Sing requires only a speech reference, lyrics, and a style caption, without target-speaker singing recordings, explicit melody conditions, or parameter updates.
To bridge the speech--singing condition gap, R$^2$Sing introduces low-rank direction transfer and reward-guided conditional sampling while preserving the vocal identity of the target speaker.
We further introduce CDTS-Prob, a probabilistic metric for evaluating cross-domain timbre consistency between reference speech and generated singing.
Experiments show that R$^2$Sing outperforms competing generative methods and achieves performance comparable to dedicated singing voice conversion systems, while maintaining a strong balance among singing quality, lyric fidelity, and timbre consistency.
Our code is released at \url{https://github.com/Chaolei98/R2Sing}.
\end{abstract}

\section{Introduction}
\label{sec:introduction}

Recent advances in generative modeling make zero-shot voice cloning a practical approach to personalized speech synthesis~\cite{ji2025controlspeech,lee2026fc,li2026disco_speech,zhang2025survey}. Given only a short reference utterance, such systems can reproduce the voice of an unseen speaker without speaker-specific training or fine-tuning. This capability also extends to personalized singing voice generation, where systems synthesize songs in a target voice conditioned on a reference singing recording~\cite{huang2024make}.

However, these systems generally assume access to high-quality singing recordings from the target speaker~\cite{zhao2025spsinger,zhang2024stylesinger}. This requirement substantially limits their practical applicability, as most users can readily provide ordinary speech but may not have suitable singing recordings. Using speech as the reference therefore provides a more accessible and practical setting for personalized singing voice generation, motivating further research on zero-shot speech-based singing voice cloning.

\begin{figure}[t]
    \centering
    \includegraphics[width=\linewidth]{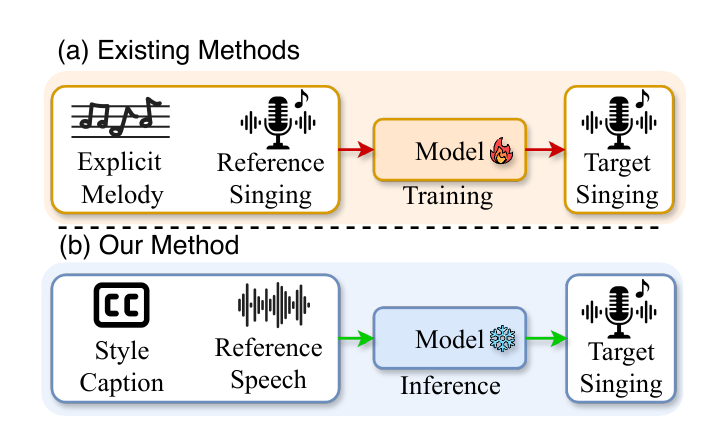}
\caption{\textbf{Comparison of existing singing voice cloning methods and R$^2$Sing.}
(a) Existing methods typically rely on an explicit melody condition or a reference singing recording and require dedicated model training.
(b) R$^2$Sing is more accessible to non-expert users, requiring a style caption and a reference speech, without additional model training.}
\label{fig:difference}
\end{figure}


Several recent studies have explored the use of speech references for personalized singing voice generation. For example, the large-scale speech generation model NaturalSpeech~2~\cite{shen2024naturalspeech} demonstrates that a speech prompt can provide speaker information for zero-shot singing synthesis. Related singing voice synthesis and style transfer methods~\cite{dai2025everyone,zhang2024tcsinger} also use speech samples to specify the target vocal identity or guide cross-domain style transfer. These studies establish the feasibility of speech-referenced singing voice cloning.
However, as illustrated in Figure~\ref{fig:difference}, existing approaches typically require explicit melody conditions and rely on dedicated models trained with both speech and singing data. These requirements make such systems more suitable for professional users and specialized settings.
\textit{These observations motivate us to develop a zero-shot speech-based singing voice cloning method that enables non-expert users to generate personalized singing from only a short speech reference, lyrics, and a natural-language description, without explicit melody conditions and additional training.}


This possibility is further supported by recent large-scale pretrained music generation models~\cite{yang2026heartmula,liu2025songgen,yang2026songbloom,lei2026levo}, which can generate stylistically similar music conditioned on a singing reference recording. 
However, a reference condition derived from speech encodes not only the speaker identity required for voice cloning but also speech-specific characteristics, such as conversational prosody, articulation, and phonation patterns. When used directly in place of a condition derived from singing, these characteristics may be transferred to the generated vocals, resulting in speech-like phrasing or recitation-like delivery. 
Therefore, enabling these foundation models to generate singing from speech while preserving the vocal identity of the target speaker becomes a key challenge.

In this paper, we present R$^2$Sing, a training-free framework for zero-shot speech-based voice cloning built upon a music foundation model~\cite{gong2026ace2}. The two ``R''s in R$^2$Sing refer to its core components: \textbf{low-\underline{r}ank direction refinement} and \textbf{\underline{r}eward-guided sampling}.
Instead of directly conditioning the generator on reference speech, R$^2$Sing explicitly bridges the gap between speech and singing in the model condition space. 
Specifically, we estimate a speech-to-singing direction from paired speech and singing representations and apply low-rank decomposition to retain its most stable and dominant components.
The resulting direction prior is then injected into the reference speech condition to obtain a singing-compatible condition while preserving the vocal identity of the target speaker. 
We further introduce a reward-guided conditional sampling strategy that adjusts the transferred condition during diffusion inference according to both singing quality and timbre preservation. 
To address the limitations of existing timbre similarity metrics caused by the substantial domain gap between speech and singing,
we propose \textbf{CDTS-Prob}, an ECAPA-based~\cite{desplanques2020ecapa} metric for evaluating cross-domain timbre consistency. 
With only a few seconds of reference speech, R$^2$Sing achieves a favorable balance among singing quality, lyric accuracy, and timbre preservation.
In summary, our contributions are fourfold:
\begin{itemize}
    \item \textbf{Practical cloning setting:} We introduce a framework for zero-shot speech-based singing voice cloning without requiring explicit melody conditions, additional model training, or target-speaker singing recordings.
    
    \item \textbf{Training-free adaptation:} We propose low-rank direction transfer and reward-guided conditional sampling to adapt speech-derived conditions toward the singing domain while preserving vocal identity.

    \item \textbf{Cross-domain timbre evaluation:} We introduce CDTS-Prob, an ECAPA-based probabilistic metric for measuring timbre consistency between speech and singing.

    \item \textbf{Strong and balanced performance:} Extensive experiments demonstrate that R$^2$Sing outperforms competing generative methods and achieves performance comparable to dedicated singing voice conversation systems.
\end{itemize}

\section{Related Work}
\label{sec:related_work}


\noindent\textbf{Zero-Shot Speech Voice Cloning:}
Zero-shot speech voice cloning aims to synthesize speech in the voice of an unseen speaker without speaker-specific training or fine-tuning. Early approaches such as YourTTS~\cite{casanova2022yourtts} achieve zero-shot voice cloning through multispeaker and multilingual modeling, showing that short speech prompts can provide transferable speaker identity and timbre information. Later, large-scale generative speech synthesis models further improve in-context timbre modeling for unseen speakers. VALL-E~\cite{vall-e2025} formulates speech synthesis as a neural audio codec language modeling task, generating personalized speech with the target speaker’s timbre from only a few seconds of reference speech. Voicebox~\cite{le2023voicebox} adopts a flow matching framework and shows strong in-context learning ability across tasks such as speech infilling, zero-shot speech synthesis, and style conversion. MaskGCT~\cite{wang2025maskgct} models semantic and acoustic tokens with a masked generative codec Transformer, achieving strong performance in generation quality, speaker similarity, and intelligibility. F5-TTS~\cite{chen2025f5} adopts a flow matching framework based on a diffusion Transformer, simplifying the speech synthesis pipeline while preserving strong zero-shot timbre consistency. These studies show that short speech prompts can effectively describe the timbre characteristics of unseen speakers. However, their generation targets are mainly ordinary speech, and they do not directly address the cross-domain gap between speech prompts and singing vocalization.

\begin{figure*}[t]
    \centering
    \includegraphics[width=\linewidth]{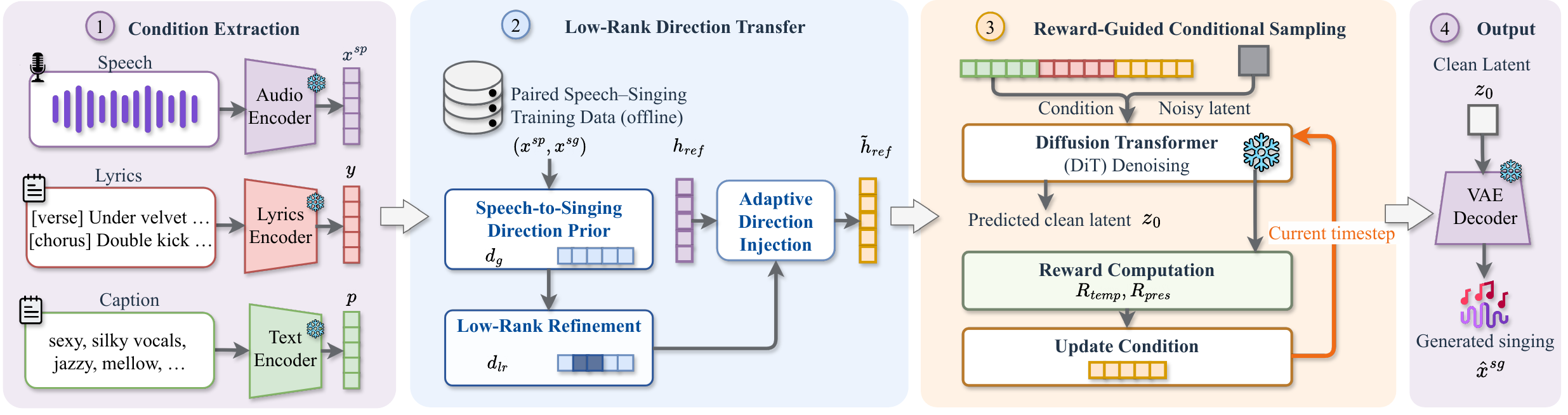}
    \caption{\textbf{Overview of R$^2$Sing, our zero-shot speech-based singing voice cloning framework.} 
(1) A speech reference, lyrics, and a style caption are encoded into conditional tokens.
(2) The speech-derived timbre condition is shifted toward the singing domain by using low-rank direction transfer.
(3) The text, lyric, and transformed speech conditions are packed into a unified sequence and fed into a diffusion transformer, where reward-guided conditional sampling guides iterative denoising based on singing quality and timbre preservation.
(4) The final clean latent is decoded by the VAE decoder into a singing waveform.}
    \label{fig:pipeline}
\end{figure*}

\noindent\textbf{Zero-Shot Singing Voice Synthesis:}
Conventional singing voice synthesis (SVS) usually generates singing voices from lyrics and musical scores. DiffSinger~\cite{liu2022diffsinger} introduces diffusion models into singing acoustic modeling, while VISinger~\cite{zhang2022visinger} enables end-to-end waveform generation from lyrics and scores. However, these methods typically rely on singing data from target singers in the training set, making them difficult to directly adapt to unseen singers. Zero-shot SVS further uses short reference audio to extract singer timbre and singing style, with most methods adopting singing voices from the target singer as the reference. StyleSinger~\cite{zhang2024stylesinger} achieves zero-shot timbre and style transfer from out-of-domain reference singing voices. MIDI-Voice~\cite{byun2024midi} and SPSinger~\cite{zhao2025spsinger} further improve expressiveness and timbre modeling under short-reference conditions.
Compared with singing references, ordinary speech is easier to obtain, but speech and singing exhibit clear domain gaps in pitch range, duration, resonance, and vocal production. NaturalSpeech 2~\cite{shen2024naturalspeech} trains a latent diffusion model on large-scale speech and singing data, enabling zero-shot singing synthesis with only a speech prompt. Everyone-Can-Sing~\cite{dai2025everyone} jointly trains SVS and singing voice conversion (SVC) models on mixed speech and singing data, and extracts the target timbre from a speech reference. TCSinger~\cite{zhang2024tcsinger} supports cross-lingual speech and singing style transfer as well as multi-level style control. Its follow-up, TCSinger 2~\cite{zhang2025tcsinger2}, further aligns speech, singing, and text prompts to enhance multilingual zero-shot singing voice synthesis. Unlike these methods, which rely on large-scale data to train dedicated generative models, R$^2$Sing adapts a pretrained music model to speech references from unseen speakers without training.

\noindent\textbf{Foundation Models for Music Generation:}
In recent years, large-scale music generation models significantly advance text-to-music generation. MusicLM~\cite{agostinelli2023musiclm} formulates text-conditioned music generation as a hierarchical sequence-to-sequence task. It can generate high-fidelity and long-range coherent music from natural language descriptions, and supports joint control from text and melody conditions. MusicGen~\cite{copet2023simple} further uses a single-stage Transformer language model to model discrete audio tokens, achieving high-quality and controllable music generation conditioned on text descriptions and melody features. Later models such as Stable Audio~\cite{evans2025stable} further improve the ability to generate long-form and high-fidelity music. More recently, ACE-Step~\cite{gong2025ace1,gong2026ace2} targets full-song generation and strengthens lyric understanding, musical structure modeling, long-range consistency, and efficient inference. 
These music foundation models provide strong generative priors for high-quality full-song generation. However, they do not by themselves address how to construct timbre conditions suitable for singing voice generation from ordinary speech of unseen speakers.
\section{Method}
\label{sec:method}

\subsection{Zero-Shot Speech-Based Singing Voice Cloning}

Given lyrics \(y\), a text prompt \(p\) describing the target musical attributes, and a reference speech signal \(x^{\mathrm{sp}}\) from the target speaker, the objective is to generate a singing waveform \(\hat{x}^{\mathrm{sg}}\):
\begin{equation}
\hat{x}^{\mathrm{sg}} = \mathcal{G}_{\theta}(y, p, x^{\mathrm{sp}}),
\end{equation}
where \(\mathcal{G}_{\theta}\) denotes a conditional music generation model parameterized by \(\theta\). The generated audio is expected to satisfy three requirements: high singing quality, accurate rendering of the given lyrics, and preservation of the speaker timbre conveyed by the reference speech. Since no singing data from the target speaker is required and no speaker-specific parameter update is performed, this setting constitutes zero-shot speech-based singing voice cloning.

This task can be naturally instantiated using existing foundation models. Taking ACE-Step 1.5~\cite{gong2026ace2} as an example, it employs a Diffusion Transformer (DiT) to generate audio in the latent space of a pretrained variational autoencoder (VAE)~\cite{bryan2024exploring}. The lyrics, caption, and reference speech are first encoded into conditioning representations:
\begin{equation}
c =
\operatorname{Concat}
\left(
\mathcal{F}_{\mathrm{lyr}}(y),
\mathcal{F}_{\mathrm{text}}(p),
\mathcal{F}_{\mathrm{ref}}(x^{\mathrm{sp}})
\right),
\end{equation}
where \(\mathcal{F}_{\mathrm{lyr}}\), \(\mathcal{F}_{\mathrm{text}}\), and \(\mathcal{F}_{\mathrm{ref}}\) denote the lyrics, caption, and reference audio encoders, respectively. Starting from Gaussian noise \(z_T \sim \mathcal{N}(0, I)\), the DiT progressively denoises the latent conditioned on \(c\) to obtain a clean latent \(z_0\), which is then decoded into the output waveform:
\begin{equation}
z_0 = \mathcal{S}_{\theta}(z_T, c),
\qquad
\hat{x}^{\mathrm{sg}} = \mathcal{D}(z_0),
\end{equation}
where \(\mathcal{S}_{\theta}\) denotes the conditional DiT sampling process and \(\mathcal{D}\) is the pretrained VAE decoder.

However, directly using \(x^{\mathrm{sp}}\) as the reference condition does not explicitly disentangle speaker timbre from the acoustic characteristics of speech. As a result, spoken prosody, articulation, and phonation may also be transferred to the generated output, leading to speech-like or recitative singing.

\begin{figure}[t]
    \centering
    \includegraphics[width=\linewidth]{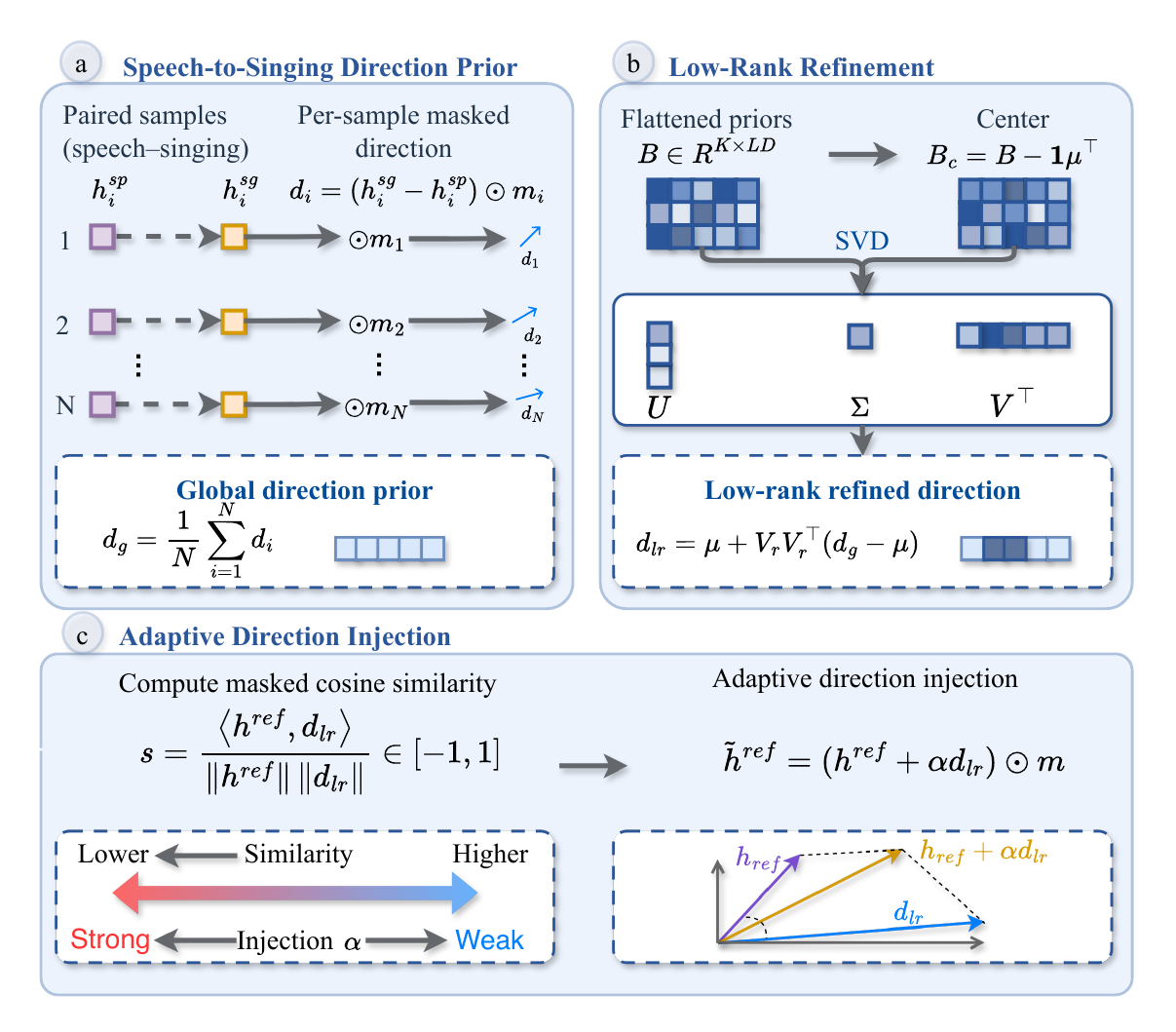}
    \caption{\textbf{Illustration of the low-rank direction transfer module.} 
    (a) For each speaker, a speech-to-singing direction prior is computed from paired speech and singing conditions of the same speaker.
    (b) The direction priors from $K$ speakers are further decomposed by SVD to extract a compact low-rank subspace, from which the target prior can be projected (\emph{e.g.,} rank-1).
    (c) The injection strength of the selected direction prior is adaptively determined according to the similarity between the input speech condition and the prior.}
    \label{fig:method}
\end{figure}

\subsection{Low-Rank Direction Transfer}

\noindent \textbf{Speech-to-Singing Direction Prior.}
To address this issue, we propose a direction transfer mechanism that shifts the reference condition from the speech domain toward the singing domain while preserving speaker identity. Specifically, as illustrated in Figure~\ref{fig:pipeline}, we estimate a speech-to-singing direction prior from paired speech and singing representations in the model condition space, and inject this prior into the reference speech condition during inference.

Let the speech and singing condition representations of the \(i\)-th paired sample be \(h_i^{\mathrm{sp}}, h_i^{\mathrm{sg}} \in \mathbb{R}^{L \times D}\), where \(L\) denotes the length of the fixed-length condition sequence and \(D\) denotes the feature dimension. Let \(m_i\) denote the joint valid-position mask of the two conditions. We define the speech-to-singing direction of this pair as
\begin{equation}
d_i =
\left(
h_i^{\mathrm{sg}} - h_i^{\mathrm{sp}}
\right)
\odot m_i,
\end{equation}
where \(\odot\) denotes element-wise masking with the mask broadcast along the feature dimension. The direction \(d_i\) represents the local displacement required to move the speech condition toward its paired singing condition in the condition space.

Using all paired samples, we construct a global singing direction prior as shown in Figure~\ref{fig:method}(a):
\begin{equation}
d_{\mathrm{g}} =
\frac{1}{N}
\sum_{i=1}^{N} d_i,
\end{equation}
where \(N\) is the number of available speech-singing pairs in the training set. Unlike the singing condition of a specific singer or segment, \(d_{\mathrm{g}}\) captures the speech-to-singing transformation structure shared across samples and thus serves as a general transfer signal.\\


\noindent \textbf{Low-Rank Refinement.}
Although the global singing direction prior \(d_{\mathrm{g}}\) provides an effective transfer signal, it may still contain redundant variations associated with the specific composition of the data. To obtain a more stable and compact singing transfer direction, we project the target direction prior onto a low-rank principal subspace.

Let \(\{d^{(k)}\}_{k=1}^{K}\) denote a set of precomputed speaker-level direction priors from the same prior group, where each \(d^{(k)} \in \mathbb{R}^{L \times D}\). After flattening each prior into \(\bar d^{(k)} = \operatorname{vec}(d^{(k)}) \in \mathbb{R}^{LD}\), we form the matrix
\begin{equation}
B =
\left[
\bar d^{(1)}, \bar d^{(2)}, \dots, \bar d^{(K)}
\right]^{\top}
\in \mathbb{R}^{K \times LD}.
\end{equation}
We then center this matrix and perform singular value decomposition as shown in Figure~\ref{fig:method}(b):
\begin{equation}
B_{\mathrm{c}} = B - \mathbf{1}\mu^{\top},
\qquad
B_{\mathrm{c}} = U \Sigma V^{\top},
\end{equation}
where \(\mathbf{1} \in \mathbb{R}^{K}\) is an all-ones vector and \(\mu \in \mathbb{R}^{LD}\) is the empirical mean of the direction priors. Retaining the top-\(r\) right singular vectors gives a low-rank subspace onto which the target direction prior is projected:
\begin{equation}
d_{\mathrm{lr}} =
\operatorname{reshape}\!\left(
\mu + V_r V_r^{\top}
\left(
\operatorname{vec}(d_{\mathrm{g}}) - \mu
\right)
\right),
\end{equation}
where \(V_r \in \mathbb{R}^{LD \times r}\) contains the first \(r\) right singular vectors, and \(\operatorname{reshape}(\cdot)\) restores the vector to a condition tensor of shape \(L \times D\).

The low-rank direction \(d_{\mathrm{lr}}\) is then used in place of
\(d_{\mathrm{g}}\) for direction injection.
During inference, given reference speech \(x^{\mathrm{sp}}\) from the target
speaker, we extract its reference condition
\(h^{\mathrm{ref}} \in \mathbb{R}^{L \times D}\) and obtain the transferred
condition as
\begin{equation}
\tilde{h}^{\mathrm{ref}}
=
\left(
h^{\mathrm{ref}} + \alpha d_{\mathrm{lr}}
\right)
\odot m,
\end{equation}
where \(m\) denotes the joint valid-position mask between the reference
condition and the low-rank direction prior.
As illustrated in Figure~\ref{fig:method}(c), the injection strength \(\alpha\) is adaptively determined from the masked
cosine similarity between \(h^{\mathrm{ref}}\) and \(d_{\mathrm{lr}}\) over
their shared valid positions, such that a lower similarity results in stronger
direction injection.
This operation shifts the reference speech representation toward a
singing-compatible region of the condition space while retaining the target
speaker's vocal identity.

In particular, when \(r=1\), the projection retains only the most dominant
principal direction.
This rank-1 approximation does not imply that the retained component is a
uniquely identifiable pure timbre factor.
Rather, it provides the most compact low-rank proxy for the cross-domain
direction and captures the most stable transformation structure shared across
the direction-prior set.

\subsection{Reward-Guided Conditional Sampling}

While singing direction transfer moves the reference condition toward the singing domain, the injected direction alone does not explicitly control how this transferred condition evolves during diffusion sampling. To further encourage singing-compatible generation while preserving speaker identity, we introduce a reward-guided sampling strategy that iteratively refines the timbre condition during inference.

We denote the raw speech-derived reference condition by \(h^{\mathrm{ref}}\), which denotes the timbre-condition branch before it is packed into the full conditioning sequence \(c\).
The direction $d_{\text{lr}}$ is used as the transfer prior and the reward-guided refinement with the transferred condition can be initialized by:
\begin{equation}
h^{(0)} =
\left(
h^{\mathrm{ref}} + \alpha d_{\mathrm{lr}}
\right)
\odot m,
\end{equation}
where \(m\) is the corresponding valid-position mask. At diffusion step \(t\), we denote the current timbre condition by \(h^{(t)}\).

Given the current noisy latent \(z_t\), we run the diffusion model conditioned on \(h^{(t)}\) and obtain the predicted clean latent \(\hat{z}_0^{(t)}\). Based on this prediction, we define a differentiable condition-space reward:
\begin{equation}
\mathcal{R}_{\mathrm{cond}}
=
\mathcal{R}_{\mathrm{temp}}
-
\lambda_{\mathrm{pres}} \mathcal{R}_{\mathrm{pres}},
\end{equation}
where \(\lambda_{\mathrm{pres}}\) is a balancing weights.

The temporal reward encourages singing-like variation in the predicted clean latent:
\begin{equation}
\mathcal{R}_{\mathrm{temp}}
=
\frac{1}{L_z-1}
\sum_{\tau=1}^{L_z-1}
\left\|
\hat{z}_{0,\tau+1}^{(t)} - \hat{z}_{0,\tau}^{(t)}
\right\|_2^2,
\end{equation}
where \(L_z\) denotes the temporal length of the predicted clean latent. 
The preservation term penalizes excessive deviation from the original reference condition:
\begin{equation}
\mathcal{R}_{\mathrm{pres}}
=
\operatorname{MSE}_{m}
\left(
h^{(t)}, h^{\mathrm{ref}}
\right),
\end{equation}
where \(\operatorname{MSE}_{m}\) denotes the mean squared error computed only over positions indicated by the mask \(m\).

At each diffusion step, we perform gradient ascent on the reward objective with respect to the current timbre condition. 
The resulting gradient is projected onto the initial transfer direction and normalized over valid positions before the update.
The timbre condition is then refined as
\begin{equation}
h^{(t+1)} = h^{(t)} + \eta_t \tilde{g}^{(t)},
\end{equation}
where \(\tilde{g}^{(t)}\) denotes the projected and normalized reward gradient, and \(\eta_t\) is a step size following a smooth bell-shaped schedule over the diffusion trajectory. 
The refined condition $h^{(t+1)}$ is then repacked into the conditioning sequence to recompute the DiT prediction at the current diffusion timestep before the solver update.
In this way, reward guidance is tightly coupled with sampling, progressively steering the condition toward a more singing-compatible region while retaining speaker-related information from the reference.
\begin{table*}[t]
\centering
\begin{adjustbox}{width=\textwidth}
\begin{tabular}{lccccccccc}
\toprule[1pt]
\multirow{2}{*}{Method}
& \multicolumn{3}{c}{English}
& \multicolumn{3}{c}{Chinese}
& \multicolumn{3}{c}{Average} \\
\cmidrule(lr){2-4}
\cmidrule(lr){5-7}
\cmidrule(lr){8-10}
& SingMOS $\uparrow$
& WER $\downarrow$
& CDTS-Prob $\uparrow$
& SingMOS $\uparrow$
& CER $\downarrow$
& CDTS-Prob $\uparrow$
& SingMOS $\uparrow$
& Avg. Error Rate $\downarrow$
& CDTS-Prob $\uparrow$ \\
\midrule
\multicolumn{10}{l}{\textit{\textbf{Two-stage generation-and-conversion pipelines}}}\\
Seed-VC~\cite{liu2024seed}    & 3.06& 0.09& 0.93& 3.19& 0.35& 0.99& 3.13& 0.22& 0.96\\
SaMoye-SVC~\cite{wang2024samoye} & 2.98& 0.72& 0.5& 2.66& 0.84& 0.8& 2.82& 0.78& 0.65\\
\midrule
\multicolumn{10}{l}{\textit{\textbf{Direct personalized singing generation methods}}}\\
SongGen~\cite{liu2025songgen} & 2.07& 0.96& 0.39& --& --& -- & --& -- & -- \\
LeVo 2~\cite{lei2026levo2}  & 4.16& 0.26& 0.25& 3.75& 0.6& 0.36& 3.96 & 0.43& 0.31\\
YuE~\cite{yuan2025yue} & 3.64 & 0.22& 0.08& 2.21& 0.81& 0.29& 2.93& 0.52& 0.19\\
Baseline
& 2.96 & 0.25 & 0.98
& 2.67 & 0.54 & 0.94
& 2.82& 0.40 & 0.96\\
\rowcolor{gray!15} R$^2$Sing
& 3.21 & 0.15 & 0.98
& 2.83 & 0.47 & 0.96
& 3.02 & 0.31& 0.97\\
\bottomrule[1pt]
\end{tabular}
\end{adjustbox}
\caption{
\textbf{Results under the intra-lingual setting.}
The reference speech and input lyrics are in the same language.
}
\label{tab:same_language}
\end{table*}

\begin{table*}[t]
\centering
\begin{adjustbox}{width=\textwidth}
\begin{tabular}{lccccccccc}
\toprule[1pt]
\multirow{2}{*}{Method}
& \multicolumn{3}{c}{English}
& \multicolumn{3}{c}{Chinese}
& \multicolumn{3}{c}{Average} \\
\cmidrule(lr){2-4}
\cmidrule(lr){5-7}
\cmidrule(lr){8-10}
& SingMOS $\uparrow$
& WER $\downarrow$
& CDTS-Prob $\uparrow$
& SingMOS $\uparrow$
& CER $\downarrow$
& CDTS-Prob $\uparrow$
& SingMOS $\uparrow$
& Avg. Error Rate $\downarrow$
& CDTS-Prob $\uparrow$ \\
\midrule
\multicolumn{10}{l}{\textit{\textbf{Two-stage generation-and-conversion pipelines}}}\\
Seed-VC~\cite{liu2024seed}    & 3.55& 0.09& 0.92& 2.7& 0.41& 0.94& 3.13& 0.25& 0.93\\
SaMoye-SVC~\cite{wang2024samoye} & 3.07& 0.71& 0.73& 2.6& 0.87& 0.5& 2.84& 0.79& 0.62\\
\midrule
\multicolumn{10}{l}{\textit{\textbf{Direct personalized singing generation methods}}}\\
LeVo 2~\cite{lei2026levo2}  & 4.02& 0.21& 0.12& 3.64& 0.41& 0.16& 3.83&  0.31& 0.14\\
YuE~\cite{yuan2025yue} & 3.37& 0.37& 0.17& 2.44& 0.87& 0.11& 2.91& 0.62& 0.14\\
Baseline
& 3.06 & 0.2 & 0.88
& 2.6 & 0.68 & 0.94
& 2.83 & 0.44& 0.91\\
\rowcolor{gray!15} R$^2$Sing
& 3.2 & 0.11 & 0.9
& 2.74 & 0.63 & 0.96
& 2.97 & 0.37& 0.93\\
\bottomrule[1pt]
\end{tabular}
\end{adjustbox}
\caption{
\textbf{Results under the cross-lingual setting.}
The reference speech and input lyrics are in different languages.
}
\label{tab:cross_language}
\end{table*}

\begin{table}[t]
\centering
\setlength{\tabcolsep}{3.2pt}
\renewcommand{\arraystretch}{1.08}
\begin{adjustbox}{width=\linewidth}
\begin{tabular}{ccccccccc}
\toprule[1pt]
\multirow{2}{*}{$LRR$}
& \multirow{2}{*}{$R_{temp}$}
& \multirow{2}{*}{$R_{pres}$}
& \multicolumn{3}{c}{English}
& \multicolumn{3}{c}{Chinese} \\
\cmidrule(lr){4-6}
\cmidrule(lr){7-9}
& & 
& SingMOS $\uparrow$
& WER $\downarrow$
& CDTS-Prob $\uparrow$
& SingMOS $\uparrow$
& CER $\downarrow$
& CDTS-Prob $\uparrow$ \\
\midrule
-- &-- & --                                   & 2.96 & 0.25 & 0.98 & 2.67 & 0.54 & 0.94\\
\checkmark &-- & --                         & 3.07 & 0.22 & 0.96& 2.75& 0.52& 0.95\\
\checkmark &\checkmark & --                  & 3.14 & 0.18& 0.95& 2.82& 0.52& 0.93\\
\checkmark &-- & \checkmark              & 2.95& 0.20& 0.98& 2.71& 0.48& 0.96 \\
\checkmark & \checkmark & \checkmark & 3.21 & 0.15 & 0.98 & 2.83 & 0.47 & 0.96 \\
\bottomrule[1pt]
\end{tabular}
\end{adjustbox}
\caption{\textbf{Ablation study of low-rank direction transfer and individual reward terms.} Since reward-guided sampling relies on the transferred direction, all reward-guided variants are evaluated with low-rank direction transfer enabled.}
\label{tab:different_r}
\end{table}

\section{Experiment}
\label{sec:experiment}

\subsection{Experimental Setting}

\noindent \textbf{Dataset:}
We use four datasets for three distinct purposes. To estimate the speech-to-singing direction prior, we use only the Chinese and English subsets of GTSinger~\cite{zhang2024gtsinger}. These subsets contain 29.72 hours of singing recordings and 5.89 hours of paired speech recordings from five professional singers. For zero-shot speech references, we use VCTK~\cite{yamagishi2019vctk} for English and AISHELL-3~\cite{shi2020aishell} for Chinese. From each corpus, we select 20 speakers, including 10 male and 10 female speakers, to construct gender-balanced speech reference sets for both languages. The lyrics and music descriptions are obtained from the Lyrics-Tags-Score dataset~\cite{jiang2025advancing}, in which each sample pairs structured lyrics with a caption-style description of musical attributes. We select 5 Chinese and 5 English lyric--caption pairs, resulting in 10 generation prompts for evaluation.
\\

\noindent \textbf{Evaluation Metric:}
To comprehensively evaluate the generated samples, we employ three categories of metrics covering singing quality, lyric accuracy, and timbre similarity.

\noindent (1) \text{SingMOS:} An objective metric for singing quality assessment. SingMOS~\cite{tang2025singmos} is a perceptual quality prediction model specifically trained on singing audio. Its output approximates the human mean opinion score (MOS), providing an overall measure of the naturalness, clarity, and perceptual quality of the generated singing voice.

\noindent (2) \text{CER/WER:} Automatic speech recognition metrics for evaluating lyric accuracy. We use Whisper~\cite{radford2023whisper} to transcribe the generated singing audio and compare the resulting transcription with the target lyrics. Character error rate (CER) is adopted for Chinese samples, while word error rate (WER) is used for English samples.

\noindent (3) \text{CDTS-Prob:} A probabilistic metric for evaluating cross-domain timbre consistency. Directly computing the ECAPA cosine similarity~\cite{desplanques2020ecapa} between a speech reference and a singing output is susceptible to the domain gap between reference speech and target singing, and therefore may not accurately reflect their timbre consistency. To address this issue, we use the GTSinger dataset to estimate the similarity distribution of cross-domain pairs from the same speaker, denoted as $p_{\mathrm{same}}(s)$, and that of cross-domain pairs from different speakers, denoted as $p_{\mathrm{diff}}(s)$. Given the ECAPA cosine similarity $\hat{s}$ of a test sample, CDTS-Prob is defined as
\begin{equation}
\mathrm{CDTS\text{-}Prob}(\hat{s})
=
\frac{p_{\mathrm{same}}(\hat{s})}
     {p_{\mathrm{same}}(\hat{s}) + p_{\mathrm{diff}}(\hat{s})}.
\end{equation}
This formulation assumes equal prior probabilities for the same-speaker and different-speaker hypotheses.
The metric ranges from 0 to 1, where a higher score indicates a higher probability that the generated singing voice and the reference speech belong to the same speaker. 
Compared with the raw ECAPA cosine similarity, CDTS-Prob applies cross-domain distribution calibration and therefore provides better task relevance and interpretability.
\\

\noindent \textbf{Implementation Details:}
We use the officially released ACE-Step1.5-XL-SFT~\cite{gong2026ace2} as the backbone DiT model, together with the official VAE and Qwen3-Embedding-0.6B text encoder. Unless otherwise specified, inference uses \texttt{torch.bfloat16} precision, 50 diffusion steps, fixed random seeds, and deterministic execution.
The speech-to-singing direction priors are pre-extracted from GTSinger. For low-rank direction transfer, we perform SVD over the direction priors from the same prior group and project the target prior onto the resulting low-rank subspace, with rank 1 used by default. Reward-guided sampling is implemented in the condition space under the original dual-branch CFG framework of ACE-Step, without updating any model parameters.
For samples containing instrumental accompaniment, vocal separation is applied when necessary before computing lyric accuracy and timbre similarity. All experiments are conducted on a single NVIDIA GPU.

\subsection{Main Results}

In this section, we compare our method with a naive baseline and existing approaches.
The naive baseline directly uses speech as the audio reference for ACE-Step 1.5.
Existing approaches are grouped into two categories.
\textit{Two-stage generation-and-conversion pipelines} first generate singing from the lyrics and caption using ACE-Step 1.5, and then employ an SVC method to convert the generated vocals into the target speaker's voice using the reference speech.
In contrast, \textit{direct personalized singing generation methods} directly synthesize target-speaker singing conditioned on the reference speech, lyrics, and caption.
\begin{table}[t]
\centering
\begin{adjustbox}{width=\linewidth}
\begin{tabular}{lcccccc}
\toprule[1pt]
\multirow{2}{*}{Direction}
& \multicolumn{3}{c}{English}
& \multicolumn{3}{c}{Chinese} \\
\cmidrule(lr){2-4}
\cmidrule(lr){5-7}
& SingMOS $\uparrow$
& WER $\downarrow$
& CDTS-Prob $\uparrow$
& SingMOS $\uparrow$
& CER $\downarrow$
& CDTS-Prob $\uparrow$ \\
\midrule
w/o        & 2.96 & 0.25 & 0.98 & 2.67 & 0.54 & 0.94 \\
Random    &  2.68&  0.22&  0.97&  2.23&  0.54& 0.96 \\
Shuffled  &  2.67&  0.25&  0.97&  2.24&  0.54& 0.94 \\
Opposite  &  2.5&  0.23&  0.96&  2.17&  0.58& 0.9\\
\rowcolor{gray!15} Ours    & 3.21 & 0.15 & 0.98 & 2.83 & 0.47 & 0.96  \\
\bottomrule[1pt]
\end{tabular}
\end{adjustbox}
\caption{\textbf{Effect of different direction construction strategies.} All direction-based variants are evaluated with reward guidance enabled.}
\label{tab:direction_analysis}
\end{table}
Results under the intra-lingual and cross-lingual settings are presented in Tables~\ref{tab:same_language}
and~\ref{tab:cross_language}, respectively.
Two tables exhibit consistent trends. Compared with the Baseline that directly uses speech references, R$^2$Sing achieves stable improvements in both English and Chinese. These results indicate that the proposed method effectively reduces the recitative and rap-like characteristics caused by direct speech conditioning, while improving singing naturalness and lyric intelligibility without compromising the target timbre.
Compared with the other competing methods, R$^2$Sing provides a more balanced performance across the three evaluation dimensions. It consistently outperforms YuE~\cite{yuan2025yue} and SaMoye-SVC~\cite{wang2024samoye} on average. 
Although its SingMOS is lower than that of LeVo 2~\cite{lei2026levo2}, it achieves clear advantages in lyric accuracy and timbre consistency. 
This difference may be attributed to the fact that LeVo 2 is primarily designed for high-quality full-song generation.
Its reference audio serves as an audio prompt for zero-shot style transfer, rather than being explicitly optimized to preserve the timbre identity of a target speaker.
Seed-VC~\cite{liu2024seed} is specifically trained for zero-shot voice conversion across speech and singing. It applies timbre perturbation to reduce source-speaker leakage and uses the complete reference utterance to model fine-grained timbre information. 
It achieves higher SingMOS and lower lyric error rates in both settings, which is expected because it preserves the content and melodic structure of an already generated singing signal during voice conversion. Nevertheless, R$^2$Sing achieves comparable timbre cloning performance without requiring an additional SVC model, while supporting direct and flexible generation from lyrics and style descriptions.

\begin{figure}[t]
    \centering
    \includegraphics[width=\linewidth]{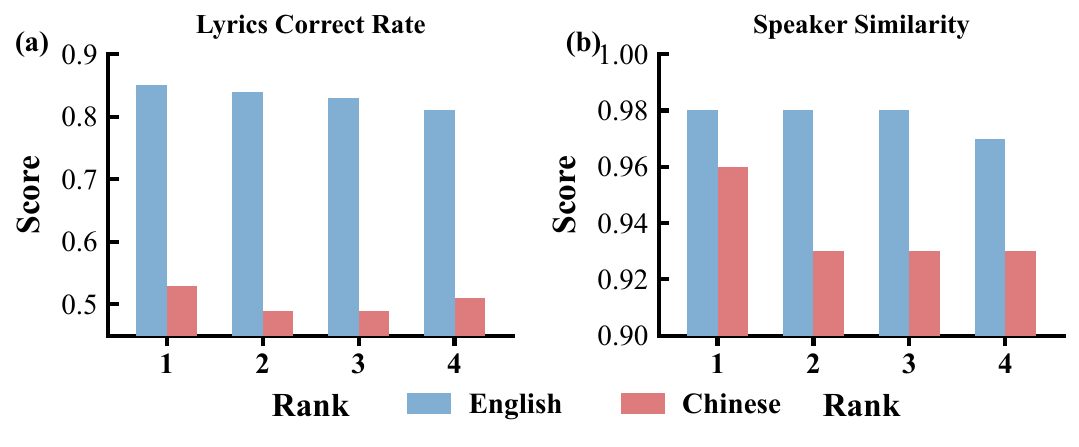}

\caption{\textbf{Performance under different retained ranks.} Lyric accuracy is computed as $1-\mathrm{WER}$ for English and $1-\mathrm{CER}$ for Chinese.}
    \label{fig:different_rank}
\end{figure}

\subsection{Ablation Studies and Analysis}

\noindent\textbf{Effectiveness of Individual Components.}
We first examine the contributions of low-rank direction transfer and overall reward guidance as shown in Table~\ref{tab:different_r}. Compared with baseline, which directly uses a speech reference, low-rank direction transfer consistently improves singing naturalness and lyric intelligibility in both English and Chinese. This result demonstrates that the proposed low-rank direction transfer effectively shifts the speech-derived condition toward the singing domain. Based on this, the addition of overall reward-guided conditional sampling further improves performance and achieves the best balance among singing quality, linguistic accuracy, and cross-domain timbre consistency. 


\noindent\textbf{Analysis of Reward Guidance.}
We further examine the contributions of individual reward terms under the low-rank direction transfer setting.
The temporal reward $R_{temp}$ primarily improves singing naturalness and lyric intelligibility by encouraging temporal variations in the predicted clean latent, but may compromise timbre consistency.
In contrast, the preservation reward $R_{pres}$ enhances timbre consistency by limiting excessive deviations from the original speech condition, although this constraint may restrict improvements in singing quality.
The two reward terms play complementary roles in regulating the condition displacement along the speech-to-singing direction.

\noindent\textbf{Analysis of Low-Rank Direction Modeling.}
We first compare different direction construction strategies in Table~\ref{tab:direction_analysis}. Random, shuffled, and opposite directions yield no consistent improvements and generally degrade singing quality, indicating that the observed gains do not result from arbitrary perturbations of the reference condition. In contrast, our direction method consistently improves SingMOS and lyric accuracy in both languages while maintaining a high CDTS-Prob. These results demonstrate that the direction estimated from paired speech and singing conditions captures meaningful cross-domain information, whereas incorrectly constructed directions may shift the reference condition away from a region suitable for singing generation.
We further investigate the effect of the retained rank in Figure~\ref{fig:different_rank}. 
The rank-1 setting achieves the best overall balance between lyric accuracy and timbre consistency, suggesting that the dominant cross domain variation can be effectively represented by a compact low-rank direction.

\begin{figure}[t]
    \centering
    \includegraphics[width=\linewidth]{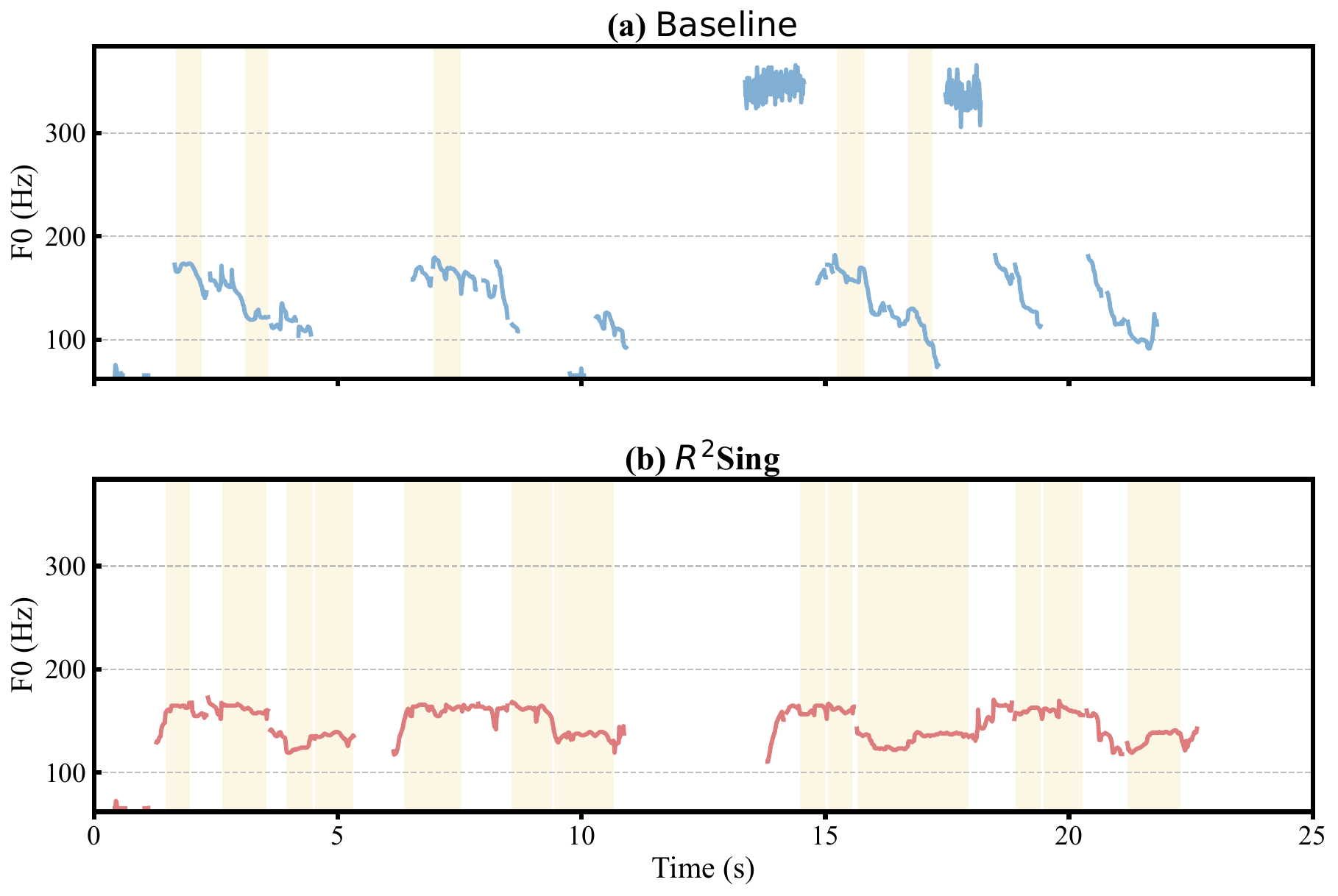}
    \caption{
\textbf{Visualization of generated $F_0$ contours.}
The Baseline and R$^2$Sing use the same lyrics, caption, and reference speech.
The shaded regions indicate segments with relatively stable local pitch
variation.
}
    \label{fig:visualization}
\end{figure}

\noindent\textbf{Visualization.}
Figure~\ref{fig:visualization} compares the $F_0$ contours produced by the Baseline and R$^2$Sing under the same lyrics, caption, and reference speech. The highlighted regions indicate segments with relatively stable local pitch variation. The Baseline contains only a few short stable segments, and its $F_0$ trajectory is more fragmented, with several abrupt pitch excursions. In contrast, R$^2$Sing produces more numerous and longer highlighted segments, indicating more sustained voiced regions, smoother local pitch variation, and clearer note holding. These observations suggest that the proposed direction transfer mitigates the speech-like or rap-like prosodic patterns introduced by direct speech conditioning and promotes acoustic characteristics that are more consistent with sustained singing.

\section{Conclusion}
\label{sec:conclusion}
We present R$^2$Sing, a training-free framework for zero-shot speech-based singing voice cloning using a pretrained music generation model. R$^2$Sing bridges the speech--singing condition gap through low-rank direction transfer and reward-guided conditional sampling, without requiring explicit melody conditions, target-speaker singing recordings, or additional model training. 
Extensive experiments demonstrate that R$^2$Sing improves singing quality and lyric accuracy over direct speech conditioning while preserving strong target-speaker timbre consistency, and achieves competitive performance against both two-stage conversion pipelines and direct generation methods. 
Overall, R$^2$Sing provides a practical and accessible solution for personalized singing voice generation from readily available speech recordings.

\section*{Acknowledgments}
This work is supported in part by the National Natural Science Foundation of China (62676086, 62672109), the SEU Kunpeng\&Ascend Center of Cultivation, and the CIPS-SMP-Zhipu Large Model Fund. We thank the Big Data Computing Center of Southeast University for providing computational resources.

\bibliography{aaai2027}

\ifwithsupp
    \clearpage
    \appendix
    \section*{Supplementary Materials}

\subsection{Algorithmic Details}

Algorithms~\ref{alg:direction_construction} and~\ref{alg:r2sing_inference}
summarize the offline direction construction and training-free inference
procedure of R$^2$Sing, respectively. Paired speech--singing data are used only
in the offline stage to estimate reusable speech-to-singing direction priors.
Specifically, we extract speech and singing reference conditions with the
frozen ACE-Step 1.5~\cite{gong2026ace2} reference encoder, compute their masked differences, and
construct a low-rank direction prior from the resulting speaker-level direction
database. This stage does not update ACE-Step 1.5 or train any additional
speaker-specific model.

During inference, R$^2$Sing takes a reference speech recording, lyrics, and a
style caption as inputs. All pretrained modules, including the diffusion transformer (DiT) backbone,
variational autoencoder (VAE), lyrics encoder, text encoder, and reference encoder, remain frozen. The
speech-derived reference condition is shifted toward the singing domain using
the precomputed low-rank direction prior and is further refined by
condition-space reward guidance during diffusion sampling. 
No model parameter
update, speaker-specific fine-tuning, target-speaker singing recording, explicit
score, or $F_0$ input is required.

\begin{table}[t]
\centering
\begin{adjustbox}{width=\linewidth}
\begin{tabular}{lcccccc}
\toprule
\multirow{2}{*}{Reference Condition}
& \multicolumn{3}{c}{English}
& \multicolumn{3}{c}{Chinese} \\
\cmidrule(lr){2-4}
\cmidrule(lr){5-7}
& SingMOS $\uparrow$
& WER $\downarrow$
& CDTS-Prob $\uparrow$
& SingMOS $\uparrow$
& CER $\downarrow$
& CDTS-Prob $\uparrow$ \\
\midrule
Noise, 20 dB SNR         & 2.67 & 0.08 & 0.89 & 2.26 & 0.39 & 1.00 \\
Noise, 10 dB SNR         & 3.01 & 0.05 & 0.65 & 2.17 & 0.48 & 1.00 \\
Noise, 0 dB SNR          & 2.18 & 0.05 & 0.25 & 2.05 & 0.43 & 0.93 \\
Reverberation            & 3.54 & 0.15 & 1.00 & 2.80 & 0.38 & 1.00 \\
Microphone response      & 3.57 & 0.13 & 0.99 & 2.62 & 0.33 & 1.00 \\
Low-bitrate compression  & 3.55 & 0.17 & 1.00 & 2.38 & 0.37 & 0.99 \\
Slow speech              & 3.00 & 0.15 & 0.97 & 2.11 & 0.39 & 0.77 \\
Fast speech              & 3.34 & 0.19 & 0.71 & 2.01 & 0.56 & 0.68 \\
Pitch-shifted speech     & 3.02 & 0.14 & 0.97 & 1.93 & 0.88 & 0.84 \\
\rowcolor{gray!15} Clean reference          & 3.64 & 0.04 & 1.00 & 2.91 & 0.45 & 1.00 \\
\bottomrule
\end{tabular}
\end{adjustbox}
\caption{\textbf{Robustness to reference speech variations.}
We evaluate the effects of additive noise, reverberation, microphone response, low-bitrate compression, speaking rate, and pitch variation on singing quality, lyric accuracy, and cross-domain timbre similarity.}
\label{tab:reference_robustness_compact}
\end{table}

\subsection{Robustness to Reference Speech Variations.}
For each language, we select one speaker and generate five samples using different prompts under each reference condition. As shown in Table~\ref{tab:reference_robustness_compact}, clean references generally yield the best overall performance. Additive noise mainly degrades singing quality and timbre consistency, with the strongest degradation observed at 0~dB SNR. In English, CDTS-Prob decreases from 1.00 with clean speech to 0.25 at 0~dB SNR, while SingMOS drops from 3.64 to 2.18. By contrast, the Chinese results retain relatively high timbre similarity under additive noise, although singing quality consistently decreases.
R$^2$Sing is comparatively robust to reverberation, microphone response, and low-bitrate compression. 
These distortions largely preserve timbre consistency in both languages, while affecting singing quality and lyric accuracy to varying degrees.
Variations in speaking rate and pitch have a more pronounced effect. In particular, fast speech reduces CDTS-Prob to 0.71 and 0.68 for English and Chinese, respectively, while pitch-shifted Chinese speech results in the highest CER of 0.88. These results suggest that channel distortions primarily affect generation quality, whereas substantial prosodic changes in the reference speech can interfere with both timbre preservation and lyric generation. Since the analysis uses one speaker per language, the results should be regarded as a controlled case study rather than a speaker-level population evaluation.

\begin{figure}[t]
    \centering
    \includegraphics[width=\linewidth]{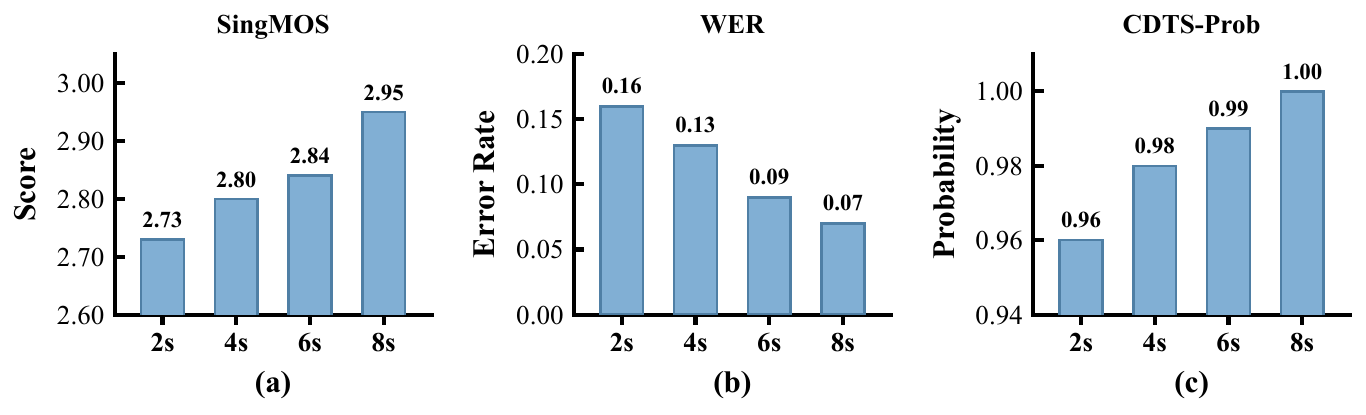}
\caption{\textbf{Effect of reference speech duration.} Duration denotes the amount of unique reference speech before being repeated to 30 seconds as model input. Higher SingMOS and CDTS-Prob scores and lower WER indicate better performance.}
    \label{fig:duration}
\end{figure}

\subsection{Effect of Reference Duration.}
We evaluate the effect of reference duration using one English speaker and report the average results over five songs with different lyrics and style captions. As shown in Fig.~\ref{fig:duration}, increasing the amount of unique reference speech consistently improves overall performance. When the duration increases from 2 to 8 seconds, SingMOS rises from 2.73 to 2.95, while WER decreases from 0.16 to 0.07, indicating improved singing quality and lyric intelligibility. CDTS-Prob also increases from 0.96 to 1.00, suggesting that longer reference speech provides more complete speaker characteristics and facilitates more reliable timbre preservation. Nevertheless, the relatively strong results obtained with only 2 seconds of speech demonstrate that R$^2$Sing can already capture the target timbre from a very short reference. 
Since this experiment is conducted on a single speaker, the results should be interpreted as a controlled duration analysis rather than a speaker-level generalization study.

\subsection{Audio Demo}
We provide an anonymized offline audio demo webpage to demonstrate zero-shot speech-based singing voice cloning\footnote{https://github.com/Chaolei98/R2Sing}. 
\begin{algorithm}[t]
\caption{Construction of the Low-Rank Direction}
\label{alg:direction_construction}
\begin{algorithmic}[1]

\Require Speech--singing samples
$\{(x_n^{\mathrm{sp}},x_n^{\mathrm{sg}},i_n)\}_{n=1}^{N}$,
where $i_n\in\{1,\ldots,K\}$ denotes the speaker index
\Require Frozen reference encoder
$\mathcal{F}_{\mathrm{ref}}$
\Require Valid-position masks
$\{\mathbf{m}_n\}_{n=1}^{N}$
\Require Retained rank $r$
\Ensure Low-rank direction prior
$\mathbf{d}_{\mathrm{lr}}\in\mathbb{R}^{L\times D}$

\Statex
\Statex \textbf{Stage 1: Speech-to-Singing Direction Transfer}

\For{$n=1,2,\ldots,N$}
    \State Extract the paired reference conditions:
    \Statex \hspace{\algorithmicindent}
    $\mathbf{h}_{n}^{\mathrm{sp}}
    \gets
    \mathcal{F}_{\mathrm{ref}}
    \bigl(x_{n}^{\mathrm{sp}}\bigr)$,
    $\quad
    \mathbf{h}_{n}^{\mathrm{sg}}
    \gets
    \mathcal{F}_{\mathrm{ref}}
    \bigl(x_{n}^{\mathrm{sg}}\bigr)$

    \State Compute the masked sample-level direction:
    \Statex \hspace{\algorithmicindent}
    $\mathbf{d}_{n}
    \gets
    \bigl(
        \mathbf{h}_{n}^{\mathrm{sg}}
        -
        \mathbf{h}_{n}^{\mathrm{sp}}
    \bigr)
    \odot
    \mathbf{m}_{n}$
\EndFor

\State Compute the global direction:
\Statex \hspace{\algorithmicindent}
$\mathbf{d}_{\mathrm{g}}
\gets
\frac{1}{N}
\sum_{n=1}^{N}
\mathbf{d}_{n}$

\Statex
\Statex \textbf{Stage 2: Low-Rank Refinement}

\For{$i=1,2,\ldots,K$}
    \State Collect the paired samples from speaker $i$:
    \Statex \hspace{\algorithmicindent}
    $\mathcal{I}_{i}
    \gets
    \{\,n\mid i_n=i\,\}$

    \State Compute the speaker-level direction prior:
    \Statex \hspace{\algorithmicindent}
    $\mathbf{d}^{(i)}
    \gets
    \frac{1}{|\mathcal{I}_{i}|}
    \sum_{n\in\mathcal{I}_{i}}
    \mathbf{d}_{n}$

    \State Vectorize the speaker-level direction prior:
    \Statex \hspace{\algorithmicindent}
    $\bar{\mathbf{d}}^{(i)}
    \gets
    \operatorname{vec}
    \bigl(\mathbf{d}^{(i)}\bigr)
    \in
    \mathbb{R}^{LD}$
\EndFor

\State Construct the direction-prior matrix:
\Statex \hspace{\algorithmicindent}
$\mathbf{B}
\gets
\begin{bmatrix}
\bar{\mathbf{d}}^{(1)}, \bar{\mathbf{d}}^{(2)}, \cdots, \bar{\mathbf{d}}^{(K)}
\end{bmatrix}
^{\top}\in
\mathbb{R}^{K\times LD}$

\State Compute the mean direction:
\Statex \hspace{\algorithmicindent}
$\boldsymbol{\mu}
\gets
\frac{1}{K}
\sum_{i=1}^{K}
\bar{\mathbf{d}}^{(i)}$

\State Center the direction-prior matrix:
\Statex \hspace{\algorithmicindent}
$\mathbf{B}_{\mathrm{c}}
\gets
\mathbf{B}
-
\mathbf{1}\boldsymbol{\mu}^{\top}$

\State Perform singular value decomposition:
\Statex \hspace{\algorithmicindent}
$\mathbf{B}_{\mathrm{c}}
=
\mathbf{U}
\boldsymbol{\Sigma}
\mathbf{V}^{\top}$

\State Retain the top-$r$ right singular vectors:
\Statex \hspace{\algorithmicindent}
$\mathbf{V}_{r}
\gets
\mathbf{V}_{[:,\,1:r]}$

\State Project the global direction onto the low-rank subspace:
\Statex \hspace{\algorithmicindent}
$\begin{aligned}
\bar{\mathbf{d}}_{\mathrm{lr}}
\gets\;&
\boldsymbol{\mu}
+
\mathbf{V}_{r}\mathbf{V}_{r}^{\top}
\Bigl(
    \operatorname{vec}
    \bigl(\mathbf{d}_{\mathrm{g}}\bigr)
    -
    \boldsymbol{\mu}
\Bigr)
\end{aligned}$

\State Restore the original condition shape:
\Statex \hspace{\algorithmicindent}
$\mathbf{d}_{\mathrm{lr}}
\gets
\operatorname{reshape}_{L\times D}
\bigl(
    \bar{\mathbf{d}}_{\mathrm{lr}}
\bigr)$

\State \Return $\mathbf{d}_{\mathrm{lr}}$

\end{algorithmic}
\end{algorithm}

\noindent The demo contains both English and Chinese examples. 
Within each example, both systems use identical lyrics, style captions, and speech references.
For each example, we provide a speech reference from the target speaker together with singing voices generated by ACE-Step 1.5 and R$^2$Sing, enabling direct comparison between the two systems. All audio files are stored locally, and no Internet connection is required. To access the demo, please extract \texttt{supplemental-audio-demo.zip}, keep the directory structure unchanged, and open \texttt{index.html} in a web browser. We recommend listening with headphones for a clearer comparison of singing quality and timbre similarity.

\begin{algorithm}[t]
\caption{Training-Free Inference of R$^2$Sing}
\label{alg:r2sing_inference}
\begin{algorithmic}[1]

\Require Reference speech $x^{\mathrm{sp}}$, Lyrics $y$, and caption $p$
\Require Low-rank direction prior $\mathbf{d}_{\mathrm{lr}}$
\Require Frozen lyrics encoder $\mathcal{F}_{\mathrm{lyr}}$, text encoder $\mathcal{F}_{\mathrm{text}}$, reference encoder $\mathcal{F}_{\mathrm{ref}}$
\Require Frozen ACE-Step DiT model and VAE decoder $\mathcal{D}$
\Require Joint valid-position mask $\mathbf{m}$
\Require Preservation weight $\lambda_{\mathrm{pres}}$
\Require Sampling steps $T$, CFG scale $w$, reward step sizes $\{\eta_t\}_{t=1}^{T}$
\Ensure Generated singing waveform $\hat{x}^{\mathrm{sg}}$

\State Encode the lyrics and style caption:
\Statex \hspace{\algorithmicindent}
$\mathbf{h}_{\mathrm{lyr}}
\gets
\mathcal{F}_{\mathrm{lyr}}(y)$,
$\quad
\mathbf{h}_{\mathrm{text}}
\gets
\mathcal{F}_{\mathrm{text}}(p)$

\State Extract the speech-derived reference condition:
\Statex \hspace{\algorithmicindent}
$\mathbf{h}^{\mathrm{ref}}
\gets
\mathcal{F}_{\mathrm{ref}}(x^{\mathrm{sp}})$

\State Compute the adaptive transfer strength:
\Statex \hspace{\algorithmicindent}
$\alpha
\gets
\operatorname{AdaptiveScale}
\left(
\mathbf{h}^{\mathrm{ref}},
\mathbf{d}_{\mathrm{lr}}
\right)$

\State Initialize the transferred timbre condition:
\Statex \hspace{\algorithmicindent}
$\mathbf{h}_{\mathrm{cur}}
\gets
\left(
\mathbf{h}^{\mathrm{ref}}
+
\alpha\mathbf{d}_{\mathrm{lr}}
\right)
\odot\mathbf{m}$

\State Define the fixed projection direction:
\Statex \hspace{\algorithmicindent}
$\mathbf{q}\gets
\mathbf{h}_{\mathrm{cur}}-\mathbf{h}^{\mathrm{ref}}$

\State Sample the initial noisy latent:
\Statex \hspace{\algorithmicindent}
$\mathbf{z}_T
\sim
\mathcal{N}(\mathbf{0},\mathbf{I})$

\For{$t=T,T-1,\ldots,1$}

    \State Pack the current conditioning sequence:
    \Statex \hspace{\algorithmicindent}
    $\mathbf{c}_t
    \gets
    \operatorname{Pack}
    \left(
    \mathbf{h}_{\mathrm{lyr}},
    \mathbf{h}_{\mathrm{text}},
    \mathbf{h}_{\mathrm{cur}}
    \right)$

    \State Predict the velocity under dual-branch CFG:
    \Statex \hspace{\algorithmicindent}
    $\mathbf{v}_t \gets
    \operatorname{DualCFG}(\mathbf{z}_t,\mathbf{c}_t,t,w)$

    \State Compute the predicted clean latent:
    \Statex \hspace{\algorithmicindent}
    $\hat{\mathbf{z}}_0^{(t)}
    \gets \operatorname{VelocityToClean}
    (\mathbf{z}_t,\mathbf{v}_t,t)$

    \State Evaluate the condition-space reward:
    \Statex \hspace{\algorithmicindent}
    $\mathcal{R}_{\mathrm{cond}}
    \gets
    \mathcal{R}_{\mathrm{temp}}
    -
    \lambda_{\mathrm{pres}}
    \mathcal{R}_{\mathrm{pres}}$

    \State Compute the reward gradient with respect to the timbre condition:
    \Statex \hspace{\algorithmicindent}
    $\mathbf{g}_t
    \gets
    \nabla_{\mathbf{h}_{\mathrm{cur}}}
    \mathcal{R}_{\mathrm{cond}}$

    \State Project and normalize the gradient:
    \Statex \hspace{\algorithmicindent}
    $\tilde{\mathbf{g}}_t
    \gets
    \operatorname{Norm}
    \left(
    \operatorname{Proj}_{\mathbf{q}}
    (\mathbf{g}_t)
    \right)$

    \State Update only the timbre condition:
    \Statex \hspace{\algorithmicindent}
    $\mathbf{h}_{\mathrm{cur}}
    \gets
    \mathbf{h}_{\mathrm{cur}}
    +
    \eta_t\tilde{\mathbf{g}}_t$

    \State Repack the updated conditioning sequence:
    \Statex \hspace{\algorithmicindent}
    $\widetilde{\mathbf{c}}_t
    \gets
    \operatorname{Pack}
    \left(
    \mathbf{h}_{\mathrm{lyr}},
    \mathbf{h}_{\mathrm{text}},
    \mathbf{h}_{\mathrm{cur}}
    \right)$

    \State Recompute the velocity with the updated condition:
    \Statex \hspace{\algorithmicindent}
    $\widetilde{\mathbf{v}}_t
    \gets
    \operatorname{DualCFG}
    \left(
    \mathbf{z}_t,
    \widetilde{\mathbf{c}}_t,
    t,
    w
    \right)$

    \State Perform one diffusion solver step:
    \Statex \hspace{\algorithmicindent}
    $\mathbf{z}_{t-1}
    \gets
    \operatorname{SolverStep}
    \left(
    \mathbf{z}_t,
    \widetilde{\mathbf{v}}_t,
    t
    \right)$

\EndFor

\State Decode the final clean latent:
\Statex \hspace{\algorithmicindent}
$\hat{x}^{\mathrm{sg}}
\gets
\mathcal{D}(\mathbf{z}_0)$

\State \Return $\hat{x}^{\mathrm{sg}}$

\end{algorithmic}
\end{algorithm}
\fi


\end{document}